\documentclass[11pt]{article}
\usepackage[a4paper,margin=1in]{geometry}
\usepackage{placeins}

\usepackage{amsthm}
\usepackage{letltxmacro}
\makeatletter
\LetLtxMacro\MGamsproof\proof
\let\endMGamsproof\endproof
\renewenvironment{proof}[1][]{\if\relax\detokenize{#1}\relax\MGamsproof\else\MGamsproof[Proof #1]\fi}{\endMGamsproof}
\makeatother
\usepackage{amsmath,amsfonts,amssymb}
\usepackage{cleveref}
\usepackage{algorithmic}
\usepackage{algorithm}
\usepackage[normalem]{ulem} \usepackage{array}
\usepackage[caption=false,font=normalsize,labelfont=sf,textfont=sf]{subfig}
\usepackage{textcomp}
\usepackage{stfloats}
\usepackage{url}
\usepackage{verbatim}
\usepackage{natbib}
\usepackage{bm}
\usepackage{diagbox}
\usepackage{multirow}
\usepackage{graphicx}
\usepackage{color}
\usepackage{tablefootnote}
\usepackage{tabularx}
\usepackage{booktabs}
\usepackage{multirow}
\usepackage{float}
\usepackage{newtxtext}
\usepackage[subscriptcorrection]{newtxmath}
\usepackage{anyfontsize}

\definecolor{darkred}{RGB}{150,50,50}
\definecolor{brown}{RGB}{250,100,100}
\definecolor{green}{RGB}{000,150,100}
\definecolor{navy}{RGB}{000,000,100}

\def \Pp {\operatorname{pr}}
\def \Ep {{\mathbb E}}
\def \Vp {{\rm V a r }}

\def\RR{\mathbb{R}}

\def\PP{\operatorname{pr}}

\def\Ep{\mathbb{E}_{\mathrm{P}}}
\def\Vp{\mathrm{Var}_{\mathrm{P}}}
\def\Covp{\mathrm{Cov}_{\mathrm{P}}}
\def\Cov{\mathrm{Cov}}

\def\bSigma{\boldsymbol{\Sigma}}

\def\bv{\mathbf{v}}

\def\diff{\mathrm{diff}}
\def\tW{\widetilde{W}}

\def\wh{\widehat}

\def\wt{\widetilde}
\def\dto{\xrightarrow{d}}

\usepackage[dvipsnames]{xcolor}
\DeclareRobustCommand{\datasettag}{}
\AtBeginDocument{\let\mgcpdthebibliography\thebibliography
  \def\thebibliography#1{\mgcpdthebibliography{#1}\DeclareRobustCommand{\datasettag}{\textnormal{[dataset]~}}}}

\def\titlefull{{{Change-point detection with multiple similarity graphs}}}

\providecommand{\vZ}{\mathbf Z}

\providecommand{\ve}{\mathbf e}

\providecommand{\vone}[1][]{\mathbf 1}  \providecommand{\ecomp}{e}
  \providecommand{\vb}{\mathbf b}  \providecommand{\secref}[1]{Section~\ref{#1}}
 \providecommand{\tbl}[2]{\caption{#1}\centering
  {\footnotesize #2\par}}

\makeatletter
\@ifundefined{tabnote}{}{}
\makeatother
\newtheorem{theorem}{Theorem}
\newtheorem{proposition}{Proposition}
\newtheorem{corollary}{Corollary}

{\theoremstyle{definition}}

\title{\titlefull}
\author{Chaoqi Wu\thanks{Centre for Biomedical Data Science, Duke-NUS Medical School, Singapore; \texttt{e1610406@u.nus.edu}}
\and Zexi Cai\thanks{Department of Mathematics, University of Macau, Taipa, Macau SAR; \texttt{zxcai@um.edu.mo}}
\and Hao Chen\thanks{Department of Statistics and Data Science, University of California, Davis, California, USA; \texttt{hxchen@ucdavis.edu}}
\and Doudou Zhou\thanks{Corresponding author. Department of Statistics and Data Science, National University of Singapore, Singapore; \texttt{ddzhou@nus.edu.sg}}}
\date{}

\begin{document}
\allowdisplaybreaks
\maketitle

\begin{abstract}
Graph-based change-point tests detect distributional changes through a similarity graph on the observations, but which graph is informative depends on the unknown form of the change. Testing graphs separately can miss evidence shared at a common candidate change-point. We propose multi-graph change-point detection, which combines several similarity graphs through their joint permutation covariance at each candidate change-point before maximizing over candidates. Using a martingale representation under the permutation null, we establish joint Gaussian-process convergence under conditions that, for a single graph, are weaker than existing ones. The limiting null distribution of the scan maximum is shown to depend only on the number of graphs and the scan range. The proposed test gives analytic $p$-values when no eigenvalue of the doubly centred graph weight matrices dominates and otherwise, as for heavy-tailed or clustered observations, uses an asymptotically valid spectral approximation. Under local alternatives, combining graphs can be much more powerful than using any single graph. In simulations with changes that preserve means and variances, the test is more powerful than the competing methods. An application to US equity returns detects a change at each of three major market events.
\end{abstract}


\section{Introduction}
\label{sec:intro}

Change-point analysis asks whether the distribution of the observations in an
ordered sequence changes at some position and, if so, where. Many procedures are designed for a change of a specified form, such as a shift in
the mean, variance, or covariance
\citep[e.g.,][]{chen2012parametric,wang2018high}.
When the form of the change is unknown, nonparametric methods compare distributions through distances, kernels, ranks, or similarity graphs 
\citep[e.g.,][]{lombard1987rank,matteson2014nonparametric,arlot2019kernel,chakraborty2021high}.
Graph-based procedures require only a similarity between pairs of
observations, so they apply to multivariate and non-Euclidean data. Several have analytic approximations to the null distribution of their scan
statistics \citep{chen2015graph,chu2019asymptotic,zhou2024ringcpd}. 

These procedures use a single similarity graph. However, the same graph construction applied to the original observations and to a nonlinear transformation of them gives different graphs, which are sensitive to different changes. For example, a change in variance may be more apparent in a graph constructed from squared coordinates, whereas a change in skewness may be more apparent after cubing them. Since the form of the change is unknown, the transformation cannot be prespecified to match it.

Table~\ref{tab:motivation} shows how much this choice of transformation matters for four existing graph-based methods: the path-based test (SWR;
\citealp{shi2017consistent}), the generalized edge-count test (GET; \citealp{chu2019asymptotic}), the weighted-graph procedure (WGB;
\citealp{nie2021weighted}), and the rank-induced-by-graph test (RING;
\citealp{zhou2024ringcpd}). We generate $n=200$ independent observations in
$\mathbb{R}^{200}$, the first 100 from $F_0=N_{200}(\mathbf{0},I_{200})$ and the
remaining 100 from one of four alternatives. Alternative A1 changes the mean,
A2 the mean and the coordinate variances, A3 only the skewness, and A4 the
mean and the kurtosis. Details are deferred to Supplementary~Section~S.1. Each
method is applied separately to the four sequences obtained from the
coordinatewise transformations $z\mapsto z^s$, $s=1,\ldots,4$. Table~\ref{tab:motivation}(a) reports, for each
method and alternative, the highest empirical power and the corresponding transformation. Throughout the paper, tests are at level $0.05$, and each
simulation result is based on 1000 replications.

\begin{table}[!htbp]

\tbl{Empirical rejection rates (\%) in the motivating example}
{\setlength{\tabcolsep}{3pt}
\begin{tabular}{lccccc}
\toprule
\multicolumn{6}{c}{(a) Best fixed transformation $s$, with its power in parentheses} \\
Alternative & SWR & GET & WGB & RING &  \\
\midrule
A1: Mean & $1\;(25.3)$ & $1\;(78.6)$ & $2\;(6.7)$ & $1\;(91.2)$ &  \\
A2: Variance + mean & $2\;(37.6)$ & $2\;(73.5)$ & $3\;(21.0)$ & $2\;(91.4)$ &  \\
A3: Skewness & $3\;(76.4)$ & $3\;(37.0)$ & $4\;(38.0)$ & $3\;(67.8)$ &  \\
A4: Kurtosis + mean & $1\;(21.5)$ & $1\;(62.2)$ & $3\;(75.9)$ & $1\;(79.8)$ &  \\
\midrule
\multicolumn{6}{c}{(b) Bonferroni combinations over $s=1,\ldots,4$, and joint MGCPD} \\
 & \multicolumn{4}{c}{Maximize then combine} & \multicolumn{1}{c}{Combine then maximize} \\
 & SWR & GET & WGB & RING & MGCPD \\
\midrule
Null & 5.4 & 4.1 & 3.8 & 4.6 & 5.0 \\
A1: Mean & 18.1 & 63.6 & 5.1 & 81.9 & 85.7 \\
A2: Variance + mean & 34.7 & 63.4 & 11.1 & 86.8 & 94.9 \\
A3: Skewness & 58.6 & 22.6 & 18.9 & 48.7 & 94.9 \\
A4: Kurtosis + mean & 14.9 & 49.6 & 63.4 & 68.1 & 92.5 \\
\bottomrule
\end{tabular}
}

\label{tab:motivation}

\end{table}

In Table~\ref{tab:motivation}(a), the best transformation changes with the
alternative for every method, and the power of every fixed transformation,
reported in Supplementary~Section~S.1, is below $30\%$
under at least one alternative, so no single transformation serves all four
changes. One way to avoid choosing the transformation is to
concatenate the four transformed versions of each observation into one
vector. The same supplementary section reports that, without standardization, the transformations with larger $s$ dominate
the distances by their magnitude. With standardization, the transformations
that do not carry the change enter the same distances and dilute the signal.
Either way, concatenation is less powerful than the best fixed transformation 
for almost every method and every alternative.

Another way is to test each transformed sequence separately and combine the $p$-values, for instance
by the Bonferroni rule $p_{\mathrm{Bonf}}=\min\{1,4\min_{1\le s\le4}p_s\}$,
where $p_s$ is the $p$-value for transformation $s$. This avoids the magnitude
problem, but in Table~\ref{tab:motivation} the Bonferroni combination is
also less powerful than the best fixed transformation for every method and
alternative, because each transformation tightens the rejection threshold
without the guarantee that it carries the change.

We propose multi-graph change-point detection (MGCPD), which uses several
similarity graphs of the same observations jointly. It builds a separate graph
from each transformed sequence, so no transformation dominates the others by
its magnitude. At each candidate change-point, it combines the statistics from
all graphs before maximizing over the candidates, so moderate evidence carried
by several graphs at the same location accumulates. Its statistic is at least as large as that computed from any single graph or any fixed linear combination of the graphs. 
The statistic is also invariant to any invertible linear recombination of the graph weight matrices, so no relative weights for combining the graphs need to be chosen. 
In
Table~\ref{tab:motivation}, MGCPD has power above $85\%$ under every
alternative and exceeds all four Bonferroni-adjusted competing methods; under
A2--A4, it also exceeds the best fixed transformation of every existing
method.

Combining several representations of the same observations has been used in related problems. In two-sample testing, kernel tests are aggregated over bandwidths or kernels \citep{schrab2023mmd,chatterjee2025boosting}, and \cite{cai2024mates} combine graph-based statistics from several similarity graphs. In change-point analysis, adaptive tests combine statistics over several norms \citep{zhang2022adaptive}, and kernel-based procedures aggregate over several kernels \citep{sun2026kap}. For a fixed candidate change-point, MGCPD reduces to the graph-based two-sample statistic of \citet{cai2024mates}. Under the change-point detection context, however, the null distribution of the proposed test requires a joint analysis across candidate change-points as a process.

The difficulty lies in the entanglement of the dependence of the graph statistics both across graphs and across candidate change-points, that is, the graphs are constructed from the same observations, while nearby candidates divide the observations into almost identical segments. For a single graph, existing analytic $p$-value approximations are based on Gaussian limits \citep{chen2015graph,chu2019asymptotic,zhou2024ringcpd}, with process tightness established for an unweighted graph \citep{chu2025tightness}. These results do not directly provide a joint process limit for several correlated weighted graphs. Moreover, the Gaussian limit itself can fail when a few eigenvalues of the centred weight matrix dominate, as may occur with heavy-tailed or clustered observations.

We address these difficulties through an exact decomposition of the centred edge-weight sums into one weighted component and one difference component. After rescaling, both components are martingales under the permutation null. With these martingales, we obtain two possible limits of the permutation null distribution.

When no eigenvalue of the centred weight matrices dominates, a set of unified martingale bounds gives both joint finite-dimensional Gaussian convergence and tightness of the process. The corresponding conditions involve only the observed graphs and, for a single graph, are weaker than existing graph conditions. After normalization by the joint permutation covariance, the temporal correlations do not depend on the graph collection. Consequently, the limiting null distribution of the scan maximum depends only on the number of graphs and the scan range, and a Woodroofe--Siegmund tail approximation provides analytic $p$-values without permutation.

When a few eigenvalues dominate, the same bounds show that the scan process asymptotically has the same distribution as a spectral approximation, which keeps the non-Gaussian parts along the corresponding eigenvectors and approximates the rest by a Gaussian process. These results motivate an adaptive $p$-value. For small samples, we use permutations; otherwise, the largest eigenvalue of a matrix constructed from all graphs determines whether to use the tail approximation or the spectral approximation.

The decomposition also explains how the two components behave under different changes. Under local alternatives, the signal enters the difference component and is determined by the multiple correlation coefficient between the likelihood score and the degrees of the graphs. This correlation can be much larger than that for any single graph, as it is taken over all combinations of the
graphs. For kernel similarity graphs on $n$ observations in dimension $d$, the difference component has nontrivial local power at the rate $(nd)^{-1/2}$ whenever the multiple correlation is positive. 
For location shifts of distributions symmetric about zero, the multiple correlation vanishes, but the weighted component can detect such shifts at a slower rate. Beyond these local alternatives, MGCPD is consistent whenever one of its graphs gives a consistent test, and its estimate of the change-point is consistent when the weighted component detects the change.

Simulations assess the type I error of MGCPD, including under heavy-tailed null distributions, and compare its performance with existing methods based on graphs, distances, kernels, and likelihoods, and with procedures that combine separate tests on the same graphs. The comparisons cover mean shifts and distributional changes that preserve coordinate means and variances. We also apply MGCPD to locate changes in daily US equity returns around major market events and in weekly US Senate voting networks around changes of Congress.

\section{Method}
\label{sec:method}
\subsection{Weighted similarity graphs and the scan statistic}
\label{ssec:graphs}
\label{ssec:teststat}
Let $Z_1,\ldots,Z_n$ be independent observations taking values in a common
sample space.
We consider the hypothesis
\(
H_{0}: Z_i \sim F_{0},
i=1, \ldots, n
\)
against the single change-point alternative
\begin{equation*}
 H_{1}: \exists\, 1 \leq \tau<n, \quad Z_{i} \sim
 \begin{cases}
F_0, & i\le \tau,\\
F_1, & i>\tau,
\end{cases}
\end{equation*}
where $F_0\neq F_1$.

MGCPD represents the observations through $S$ weighted similarity graphs
$W^{(1)},\ldots,W^{(S)}$. For each $s\in\{1,\ldots,S\}$, $W^{(s)}$ is a
symmetric nonnegative $n\times n$ matrix with zero diagonal whose entry
$W^{(s)}_{ij}$ measures the similarity between $Z_i$ and $Z_j$ in graph $s$. The graphs must be label-equivariant, that is, relabelling the observations permutes the rows and
columns of every $W^{(s)}$ by the same permutation. Examples include
kernel similarity matrices, $k$-nearest-neighbour graphs, and
similarity matrices built from the ranks of pairwise distances
\citep{zhou2023new}.

Each candidate value $t\in\{2,\ldots,n-2\}$ of $\tau$ divides the sequence into
the two segments $\{Z_i:i\le t\}$ and $\{Z_i:i>t\}$. Define the within-segment
edge-weight sums
\begin{equation*}
U_x^{(s)}(t)
=
\sum_{i,j\le t}W_{ij}^{(s)},
\qquad
U_y^{(s)}(t)
=
\sum_{i,j>t}W_{ij}^{(s)}.
\end{equation*}
We write $\Ep$, $\Vp$, and $\Covp$ for the expectation, variance, and covariance under the permutation null distribution, which places probability $1/n!$ on each of the $n!$ permutations of the order of the observations.  
MGCPD
uses the joint statistic
\begin{equation}\label{eq:TS}
T_S(t)\;=\;\bv_S(t)^\top \bSigma_S(t)^{-1}\bv_S(t),
\end{equation}
where $\bv_S(t)$ is the $2S$-vector
\begin{equation*}
\bv_S(t)=\big(U_x^{(1)}(t)-\mu_x^{(1)}(t),\,U_y^{(1)}(t)-\mu_y^{(1)}(t),\,\ldots,\,U_x^{(S)}(t)-\mu_x^{(S)}(t),\,U_y^{(S)}(t)-\mu_y^{(S)}(t)\big)^\top
\end{equation*}
of within-segment edge-weight sums centred at their permutation means
$\mu_x^{(s)}(t)=\Ep[U_x^{(s)}(t)]$ and $\mu_y^{(s)}(t)=\Ep[U_y^{(s)}(t)]$, and
$\bSigma_S(t)=\Covp(\bv_S(t))$ is its permutation-null covariance. The
Mahalanobis form accounts for the dependence of the $2S$ sums across graphs and
between the two sums of each graph.

The scan statistic is
\[
M_S
=
\max_{n_0\le t\le n_1}T_S(t),
\]
where $2\le n_0<n_1\le n-2$ specifies the scan range, over which $\bSigma_S(t)$
is assumed positive definite. We reject $H_0$ when the $p$-value of $M_S$ is not larger than the significance level $\alpha$.
Upon rejection, the change-point is estimated by
\[
\widehat{\tau}
=
\min\operatorname*{arg\,max}_{n_0\le t\le n_1}T_S(t).
\]

\subsection{Orthogonal decomposition and permutation moments}
\label{ssec:decomposition}

The statistic $T_S(t)$ decomposes into weighted and difference components, defined for each graph as
\begin{equation}
\label{eq:Uwdiff}
U_w^{(s)}(t)
=
\frac{n-t-1}{n-2}U_x^{(s)}(t)
+
\frac{t-1}{n-2}U_y^{(s)}(t),
\qquad
U_{\diff}^{(s)}(t)
=
U_x^{(s)}(t)-U_y^{(s)}(t).
\end{equation}
Write $\mu_w^{(s)}(t)=\Ep[U_w^{(s)}(t)]$ and
$\mu_{\diff}^{(s)}(t)=\Ep[U_{\diff}^{(s)}(t)]$, and define
\[
\bv_w(t)
=
\big(U_w^{(s)}(t)-\mu_w^{(s)}(t)\big)_{s=1}^S,
\qquad
\bv_{\diff}(t)
=
\big(U_{\diff}^{(s)}(t)-\mu_{\diff}^{(s)}(t)\big)_{s=1}^S,
\]
with
\[
\bSigma_w(t)=\Covp\{\bv_w(t)\},
\qquad
\bSigma_{\diff}(t)=\Covp\{\bv_{\diff}(t)\}.
\]
For a fixed $t$, the first $t$ observations and the remaining $n-t$ form two samples. The decomposition in \Cref{thm:decomposition}, the permutation means and covariances of $\bv_S(t)$, and the condition for $\bSigma_S(t)$ to be positive definite can be obtained from two-sample testing \citep[Theorems~1--3]{cai2024mates}. 
As with the weighted and difference edge-count statistics \citep{chu2019asymptotic}, $T_w$ below tends to be large under a change in location, and $T_{\diff}$ under a change in spread.

\begin{proposition}[Orthogonal decomposition]\label{thm:decomposition}
Suppose that $\bSigma_S(t)$ is positive definite. Then $\bSigma_w(t)$ and
$\bSigma_{\diff}(t)$ are positive definite, and the transformation
$(U_x^{(s)},U_y^{(s)})\mapsto(U_w^{(s)},U_{\diff}^{(s)})$ in \eqref{eq:Uwdiff}
yields
\begin{equation*}
T_S(t)
= \bv_w(t)^\top \bSigma_w(t)^{-1}\bv_w(t)
+ \bv_{\diff}(t)^\top \bSigma_{\diff}(t)^{-1}\bv_{\diff}(t)
\;=\; T_w(t)+T_{\diff}(t),
\end{equation*}
with $\Covp\big(\bv_w(t),\bv_{\diff}(t)\big)=\mathbf{0}$.
\end{proposition}

For any $\vb=(b_1,\ldots,b_S)^\top\neq\bm0$, applying \eqref{eq:Uwdiff} to the combined weight matrix $\sum_{s=1}^S b_sW^{(s)}$ gives the centred weighted and difference components $\vb^\top\bv_w(t)$ and $\vb^\top\bv_{\diff}(t)$, respectively. The corresponding statistics are therefore $\{\vb^\top\bv_w(t)\}^2/\Vp\{\vb^\top\bv_w(t)\}$ and $\{\vb^\top\bv_{\diff}(t)\}^2/\Vp\{\vb^\top\bv_{\diff}(t)\}$. The Cauchy--Schwarz inequality then gives the following result.

\begin{corollary}[Maximality and invariance]\label{cor:no-weights}
Suppose that $\bSigma_S(t)$ is positive definite. For $\vb\in\RR^S$,
$\vb\neq\bm0$, let $T_w^{\vb}(t)$ and $T_{\diff}^{\vb}(t)$
be the statistics $T_w(t)$ and $T_{\diff}(t)$ computed from the matrix
$\sum_sb_sW^{(s)}$. Then
\[
T_w(t)=\max_{\vb\neq\bm0}T_w^{\vb}(t),
\qquad
T_{\diff}(t)=\max_{\vb\neq\bm0}T_{\diff}^{\vb}(t).
\]
Consequently, $T_S(t)$ is at least the statistic \eqref{eq:TS} computed from
any single graph or fixed combination of the graphs, and $T_S(t)$ is unchanged
when $W^{(1)},\ldots,W^{(S)}$ are replaced by any invertible linear
recombination of them.
\end{corollary}

For $s,s'\in\{1,\ldots,S\}$, define
\begin{align*}
W_1^{(s)}
&=
\sum_{i,j}W_{ij}^{(s)}, &
W_2^{(s,s')}
&=
\sum_{i,j}W_{ij}^{(s)}W_{ij}^{(s')}, &
W_3^{(s,s')}
&=
\sum_i W_{i\cdot}^{(s)}W_{i\cdot}^{(s')},
\end{align*}
where $W_{i\cdot}^{(s)}=\sum_jW_{ij}^{(s)}$. The permutation means are
$\mu_x^{(s)}(t)=t(t-1)W_1^{(s)}/\{n(n-1)\}$ and
$\mu_y^{(s)}(t)=(n-t)(n-t-1)W_1^{(s)}/\{n(n-1)\}$. Define
\[
B_{w,n}^{(s,s')}
=
W_2^{(s,s')}
-\frac{2}{n-2}W_3^{(s,s')}
+\frac{W_1^{(s)}W_1^{(s')}}{(n-1)(n-2)},
\qquad
\tW_3^{(s,s')}
=
W_3^{(s,s')}
-
\frac{W_1^{(s)}W_1^{(s')}}{n}.
\]
Set \(\mathbf B_{w,n}=(B_{w,n}^{(s,s')})_{s,s'}\) and
\(\widetilde{\mathbf W}_3=(\tW_3^{(s,s')})_{s,s'}\).
For $t\le r$, the permutation covariances are
\begin{align*}
\Covp\{\bv_w(t),\bv_w(r)\}&=\frac{2t(t-1)(n-r)(n-r-1)}{n(n-1)(n-2)(n-3)}\,\mathbf B_{w,n},\\
\Covp\{\bv_{\diff}(t),\bv_{\diff}(r)\}&=\frac{4t(n-r)}{n(n-1)}\,\widetilde{\mathbf W}_3,
\end{align*}
and $\Covp\{\bv_w(t),\bv_{\diff}(r)\}=\mathbf 0$ for all $t$ and $r$, so the two components can be studied separately across candidates. Each covariance is the product of a scalar function of the two candidates and a fixed matrix of graph functionals. Since the scalar factors are positive, $\bSigma_S(t)$ is positive definite if and only if $\mathbf B_{w,n}$ and $\widetilde{\mathbf W}_3$ are. The positive definiteness of $\bSigma_S(t)$ assumed in \secref{ssec:teststat} therefore does not depend on $t$. The derivations are in Supplementary~Section~S.2.

\subsection{A default construction}
\label{ssec:pm}

In the numerical studies we use the following construction. For observations
$Z_i=(Z_{i1},\ldots,Z_{id})^\top\in\mathbb{R}^d$ and each $s\in\{1,\ldots,S\}$,
map each coordinate $z$ to $z^s$ and define the Manhattan dissimilarity
\begin{equation*}
D_{ij}^{(s)}
=
\sum_{l=1}^d
\left|
Z_{il}^s-Z_{jl}^s
\right|.
\end{equation*}
We convert each dissimilarity matrix into a rank-blended $k$-nearest-neighbour graph. Let $E^{(s)}$ denote
its undirected edge set and let $R_i^{(s)}(j)$ denote the rank of $D_{ij}^{(s)}$
among $\{D_{i\ell}^{(s)}:\ell\neq i\}$. For each $i$, select the $k_n=o(n)$
observations with the smallest blended ranks
\(
(1-\beta)R_i^{(s)}(j)+\beta R_j^{(s)}(i),
\)
with blending weight $\beta$. Including $R_j^{(s)}(i)$ favours pairs that are close in both rankings. The resulting directed graph is symmetrized by taking the union of the selected edges. Each retained edge receives the weight
\begin{equation*}
W_{ij}^{(s)}=\exp\!\big\{-(D_{ij}^{(s)}/\sigma^{(s)})^{2}\big\}\,\mathbb{I}\{\{i,j\}\in E^{(s)}\},
\end{equation*}
with the median bandwidth $\sigma^{(s)}=\mathrm{median}\{D_{ij}^{(s)}:i<j\}$.
Unless otherwise stated, we take $S=4$, $k_n=\mathrm{round}(n^{0.7})$, $\beta=0.3$ \citep{cai2024mates}, and the scan range is 
$n_0=\lceil0.1n\rceil$,
$n_1=\lfloor0.9n\rfloor$. Supplementary~Section~S.3 gives implementation details of the rank-blended $k$-nearest-neighbour graph, the sensitivity to $k_n$, and the computing cost.

\begin{figure}[!htbp]
\centering
\includegraphics[width=\textwidth]{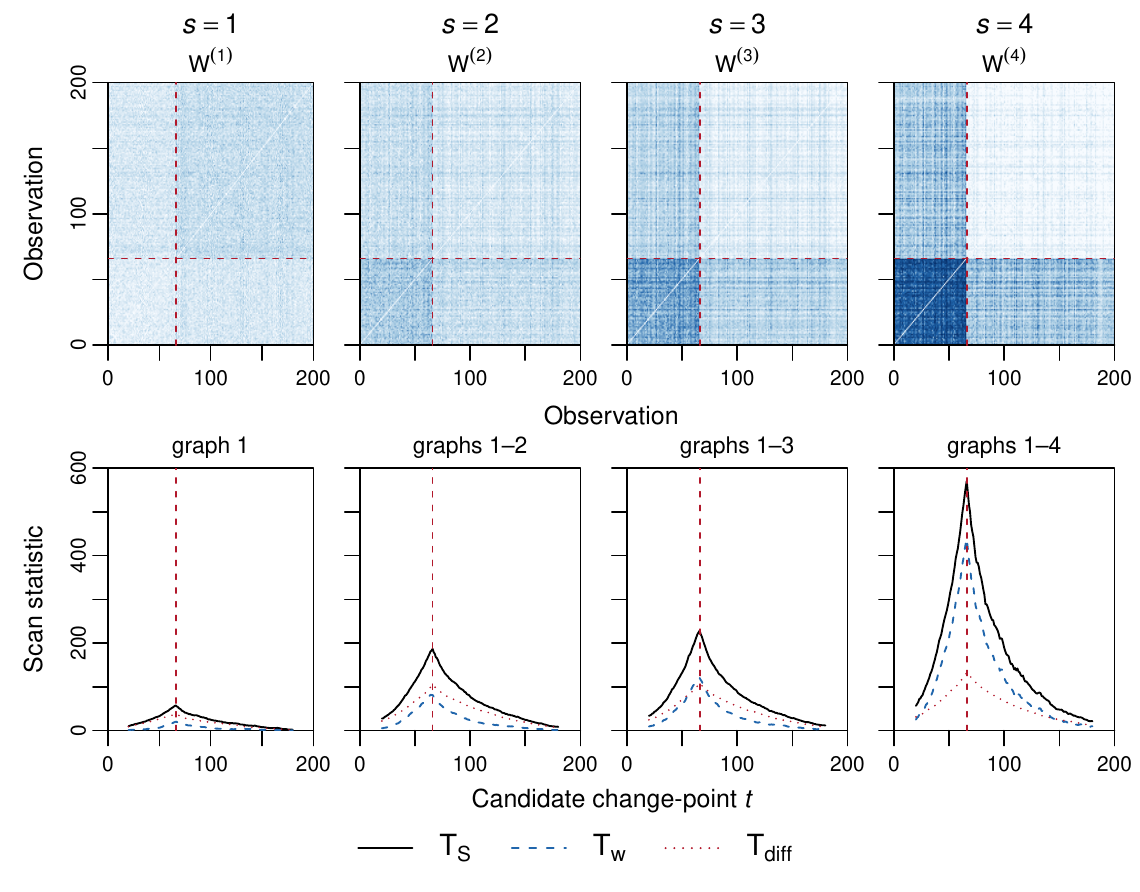}
\ifdefined\figwidth\setlength{\figwidth}{\linewidth}\fi
\caption{
Graphs of the default construction and the resulting statistics for a
location-and-tail change with independent coordinates, $F_0=N(-0.05,1)^{\otimes d}$ and
$F_1=\{0.05+\sqrt{3/5}\,t_5\}^{\otimes d}$. The top row shows the four graphs $W^{(1)},\ldots,W^{(4)}$,
built from the coordinate powers $s=1,\ldots,4$, with darker cells for larger edge weights. The bottom row shows $T_S$,
$T_w$, and $T_{\diff}$ computed from the first $S$ graphs,
$S=1,\ldots,4$. Here $n=200$, $d=500$, and $\tau=66$. Displayed quantities are
averaged over ten independent replications. Vertical dashed lines mark the true change-point.
}
\label{fig:method-illustration}
\end{figure}

Figure~\ref{fig:method-illustration} illustrates the default construction under a small location-and-tail change. In the graph with $s=1$, the two segments are barely distinguishable. As $s$ increases, the block of
edges among the observations before the change becomes darker. As a result, adding graphs makes $T_S(t)$ peak
more sharply at the true change-point.

\section{Asymptotic theory}
\label{sec:theory}

\subsection{Asymptotic null distribution}
\label{ssec:null}

Throughout this section, $S$ is fixed, and the scan range
satisfies $n_0/n\to x_0$ and $n_1/n\to x_1$ for fixed $0<x_0<x_1<1$.
Write $\wt W_{i\cdot}^{(s)}=W_{i\cdot}^{(s)}-W_1^{(s)}/n$ for the centred degree
in graph $s$, and let $\widehat\zeta^{(s)}$ be the doubly centred weight matrix
with entries
\[
\widehat\zeta_{ij}^{(s)}
=W_{ij}^{(s)}-\frac{W_{i\cdot}^{(s)}+W_{j\cdot}^{(s)}}{n-2}
+\frac{W_1^{(s)}}{(n-1)(n-2)}\quad(i\neq j),
\qquad
\widehat\zeta_{ii}^{(s)}=0,
\]
whose rows sum to zero. For every $t$, the centred components are then
\[
U_w^{(s)}(t)-\mu_w^{(s)}(t)=\sum_{i,j\le t}\widehat\zeta_{ij}^{(s)},
\qquad
U_{\diff}^{(s)}(t)-\mu_{\diff}^{(s)}(t)=2\sum_{i\le t}\wt W_{i\cdot}^{(s)}. \]
The graph functionals in $\bSigma_w(t)$ and $\bSigma_{\diff}(t)$ are therefore inner products across graphs of
the doubly centred weights and of the centred degrees,
\[
\sum_{i\neq j}\widehat\zeta_{ij}^{(s)}\widehat\zeta_{ij}^{(s')}
=B_{w,n}^{(s,s')},
\qquad
\sum_{i=1}^n\wt W_{i\cdot}^{(s)}\wt W_{i\cdot}^{(s')}=\tW_3^{(s,s')}.
\]
Let $\PP_{0,n}=F_{0,n}^{\otimes n}$ denote the null law of the observations, where $F_{0,n}$ is a distribution on a sample space $\mathcal X_n$. The results below cover a fixed distribution $F_{0,n}=F_0$ as well as distributions whose dimension grows with $n$. Convergence of the graph functionals below is understood in $\PP_{0,n}$-probability.

Under the permutation null, the centred weighted component is a quadratic form and the centred difference component a linear form in the indicators of the first $t$ observations. After normalization, both are martingales in $t$. 
We require the following conditions. The denominators in (C1)--(C3) are assumed positive with $\PP_{0,n}$-probability tending to one.

\smallskip\noindent(C1)\enspace For each $s=1,\ldots,S$,
\begin{equation*}
    \frac{\|\widehat\zeta^{(s)}\|_{\rm op}}{\|\widehat\zeta^{(s)}\|_{\rm F}}
    \to0,
\end{equation*}
where $\|\cdot\|_{\rm op}$ and $\|\cdot\|_{\rm F}$ denote the spectral and Frobenius norms.

\smallskip\noindent(C2)\enspace For each $s=1,\ldots,S$,
\begin{equation*}
    \max_{1\le i\le n}
    \frac{|\wt W_{i\cdot}^{(s)}|}{\{\tW_3^{(s,s)}\}^{1/2}}
    \to0.
\end{equation*}

\smallskip\noindent(C3)\enspace Define the cross-graph correlation matrices $\boldsymbol\Gamma_{w,n}$ and
$\boldsymbol\Gamma_{\diff,n}$ with entries
\[
        (\boldsymbol\Gamma_{w,n})_{ss'}
        =
        \frac{B_{w,n}^{(s,s')}}{\{B_{w,n}^{(s,s)}B_{w,n}^{(s',s')}\}^{1/2}},
        \qquad
        (\boldsymbol\Gamma_{\diff,n})_{ss'}
        =
        \frac{\tW_3^{(s,s')}}{\{\tW_3^{(s,s)}\tW_3^{(s',s')}\}^{1/2}}.
\]
Assume that
\begin{equation*}
        \boldsymbol\Gamma_{w,n}
        \xrightarrow{\PP_{0,n}}
        \boldsymbol\Gamma_w\succ0,
        \qquad
        \boldsymbol\Gamma_{\diff,n}
        \xrightarrow{\PP_{0,n}}
        \boldsymbol\Gamma_{\diff}\succ0,
\end{equation*}
for deterministic positive-definite correlation matrices \(\boldsymbol\Gamma_w\)
and \(\boldsymbol\Gamma_{\diff}\).

Condition (C1) requires that the doubly centred weight matrix have no
dominant eigenvalue, as in central limit theorems for quadratic forms \citep{dejong1987central}. Condition (C2) requires that no centred degree dominate. At a fixed candidate, (C2) is the Lindeberg-type condition that is necessary and sufficient for the asymptotic normality of a sum drawn without replacement
\citep[Theorem~3.1]{hajek1960limiting}. The positive definiteness in (C3) rules out asymptotic collinearity among the graphs within either component, so that the limiting covariance used to standardize $T_S$ is invertible. All three conditions involve only functionals of the observed graphs.

For a single graph, (C1)--(C3) are strictly weaker than the four conditions of \citet[Theorem~4.1]{chu2019asymptotic} and the six of \citet[Theorem~1]{zhou2024ringcpd}, on which the analytic $p$-values of these methods rely. A random graph with independent edges of probability $1/2$, drawn independently of the observations, satisfies (C1)--(C3) with probability tending to one but neither set of conditions. Supplementary~Section~S.4 proves these statements and shows that neither (C1) nor (C2) can be dropped.

Let $u=t/n\in(0,1)$ denote normalized time, and define the standardized components
\begin{align*}
Z_w^{(s)}(u)
=
\frac{U_w^{(s)}(\lfloor nu\rfloor)
-\Ep[U_w^{(s)}(\lfloor nu\rfloor)]}{\sqrt{\Vp(U_w^{(s)}(\lfloor nu\rfloor))}},
\qquad
Z_{\diff}^{(s)}(u)
=
\frac{U_{\diff}^{(s)}(\lfloor nu\rfloor)
-\Ep[U_{\diff}^{(s)}(\lfloor nu\rfloor)]}{\sqrt{\Vp(U_{\diff}^{(s)}(\lfloor nu\rfloor))}},
\end{align*}
and the $2S$-vector
\[
        \vZ_n(u)
        =
        \bigl(
        Z_w^{(1)}(u),\ldots,Z_w^{(S)}(u),
        Z_{\diff}^{(1)}(u),\ldots,Z_{\diff}^{(S)}(u) \bigr)^\top . \]
For $u,v\in[x_0,x_1]$, let $u\wedge v=\min(u,v)$, $u\vee v=\max(u,v)$,
\[
\rho_w^*(u,v)=\frac{(u\wedge v)\{1-(u\vee v)\}}{(u\vee v)\{1-(u\wedge v)\}},
\qquad
\rho_{\diff}^*(u,v)=\{\rho_w^*(u,v)\}^{1/2},
\]
and let $\mathbf G=(\mathbf G_w^\top,\mathbf G_{\diff}^\top)^\top$ be a centred Gaussian process on $[x_0,x_1]$ with continuous sample paths, independent components $\mathbf G_w$ and $\mathbf G_{\diff}$, and covariances
\[
\Cov\{G_w^{(s)}(u),G_w^{(s')}(v)\}=(\boldsymbol\Gamma_w)_{ss'}\,\rho_w^*(u,v),\quad
\Cov\{G_{\diff}^{(s)}(u),G_{\diff}^{(s')}(v)\}=(\boldsymbol\Gamma_{\diff})_{ss'}\,\rho_{\diff}^*(u,v),
\]
where $\boldsymbol\Gamma_w$ and $\boldsymbol\Gamma_{\diff}$ are the limits in (C3). The graphs enter this covariance only through $\boldsymbol\Gamma_w$ and $\boldsymbol\Gamma_{\diff}$, and time only through $\rho_w^*$ and $\rho_{\diff}^*$. Let
\[
\mathcal Q_G(u)
=\mathbf G_w(u)^\top\boldsymbol\Gamma_w^{-1}\mathbf G_w(u)
+\mathbf G_{\diff}(u)^\top
 \boldsymbol\Gamma_{\diff}^{-1}\mathbf G_{\diff}(u),
\qquad
M_G=\sup_{u\in[x_0,x_1]}\mathcal Q_G(u).
\]

\begin{theorem}[Joint Gaussian-process
convergence]\label{thm:gaussianprocess}
Suppose that $H_0$ and (C1)--(C3) hold. Then, as $n\to\infty$, the permutation null distribution of the process $\{\vZ_n(u):x_0\le u\le x_1\}$ converges to the distribution of $\mathbf G$ in $\PP_{0,n}$-probability, and the permutation null distribution of $M_S=\max_{n_0\le t\le n_1}T_S(t)$ converges to the distribution of $M_G$ in $\PP_{0,n}$-probability. Consequently, $\vZ_n$ converges in distribution to $\mathbf G$ and $M_S$ to $M_G$ under $\PP_{0,n}$. The distribution function of $M_G$ is continuous, so that $\PP_{0,n}(M_S>c_\alpha^G)\to\alpha$ for every $\alpha\in(0,1)$, where $c_\alpha^G$ is the $(1-\alpha)$-quantile of $M_G$.
\end{theorem}

Because $\mathcal Q_G$ standardizes $\mathbf G$ by $\boldsymbol\Gamma_w$ and $\boldsymbol\Gamma_{\diff}$, the distribution of $M_G$ depends only on $S$ and the scan range, so $c_\alpha^G$ serves every collection of $S$ graphs without permutation. Supplementary~Section~S.5 proves Theorem~\ref{thm:gaussianprocess}.

Condition (C1) fails when a few eigenvalues of $\widehat\zeta^{(s)}$ are comparable with $\|\widehat\zeta^{(s)}\|_{\rm F}$. Since $\widehat\zeta^{(s)}$ is symmetric, its eigenvalues $\lambda_k^{(s)}$ and orthonormal eigenvectors $\ve_k^{(s)}=(\ecomp_{k1}^{(s)},\ldots,\ecomp_{kn}^{(s)})^\top$, $k=1,\ldots,n$, give the exact identity
\[
U_w^{(s)}(t)-\mu_w^{(s)}(t)=\sum_{k=1}^n\lambda_k^{(s)}\Big(\sum_{i\le t}\ecomp_{ki}^{(s)}\Big)^2 .
\]
If the eigenvectors of these eigenvalues are spread over many observations, the corresponding terms of this sum behave as squares of Gaussian processes, and the weighted component has no Gaussian limit \citep{bhattacharya2024fluctuations}. Such eigenvalues arise when the observations form clusters, when heavy tails separate a few observations from the rest, and for a smooth kernel on the complete graph in fixed dimension \citep{koltchinskii2000random}.

The ratios in (C1) change under invertible recombination of the graphs, whereas, by Corollary~\ref{cor:no-weights}, $T_S$ does not. We therefore check (C1) for all combinations of the graphs at once. Let
\[
\mathbf K=\sum_{s,s'}(\mathbf B_{w,n}^{-1})_{ss'}\,\widehat\zeta^{(s)}\widehat\zeta^{(s')},
\]
and let $r_n$ be the largest ratio in (C1) over all combinations $\sum_sb_s\widehat\zeta^{(s)}$. Then $r_n^2\le\lambda_{\max}(\mathbf
K)\le Sr_n^2$, so for a cutoff $\epsilon>0$ the condition $\lambda_{\max}(\mathbf K)\le\epsilon^2$
bounds the ratio by $\epsilon$ for every combination (Supplementary~Section~S.6.1).

When $\lambda_{\max}(\mathbf K)$ does not tend to zero, we use a spectral approximation of the scan process. It keeps the parts of the centred weighted components along the eigenvectors of the largest eigenvalues of $\mathbf K$, with the indicators of the first $t$ observations replaced by a Gaussian process that has their permutation covariance, and replaces the parts outside these directions by an independent Gaussian process. Spectral approximations for the maximum mean discrepancy and the energy-distance change-point statistic estimate the spectrum of a limiting integral operator \citep{gretton2009fast,biau2016long}. Ours does not require the spectrum of $\mathbf K$ to converge. Supplementary~Section~S.6.2 gives the construction of the approximation, the computation of its $p$-value, and their cost.

The spectral approximation treats the two components differently. It keeps the weighted components along the retained eigenvectors, which requires that the unretained eigenvalues of $\mathbf K$ tend to zero, and that the retained eigenvectors spread over many observations. The difference component is approximated entirely by a Gaussian process, which requires that no individual centred degree dominate. 
In the following conditions, $P_D$ is the orthogonal projection onto the span of the centred degree vectors $(\wt W_{1\cdot}^{(s)},\ldots,\wt W_{n\cdot}^{(s)})^\top$, $s=1,\ldots,S$, that is, $(P_D)_{ij}=\sum_{s,s'}(\widetilde{\mathbf W}_3^{-1})_{ss'}\wt W_{i\cdot}^{(s)}\wt W_{j\cdot}^{(s')}$:

\smallskip\noindent(S1)\enspace The spectral approximation retains the eigenvectors of the $m_n$ largest eigenvalues of $\mathbf K$, where $m_n\le\overline{m}$ for a fixed $\overline{m}$ and these eigenvalues are at least a fixed $\kappa_*>0$ when $m_n>0$. The largest eigenvalue of $\mathbf K$ that is not retained tends to zero.

\smallskip\noindent(S2)\enspace $\max_i\mathbf K_{ii}\to0$ and $\max_i(P_D)_{ii}\to0$.

\smallskip\noindent(S3)\enspace Along every subsequence on which the distribution of the maximum under the spectral approximation converges, the limit has a continuous distribution function.

\begin{theorem}[Spectral approximation]\label{thm:spectral-approx}
Suppose that the covariance matrices in $T_S$ are positive definite and that (S1)--(S3) hold. Given the graphs, write $\Pp$ for probabilities under the permutation null and $\Pp^{\mathrm{spec}}$ for probabilities under the spectral approximation. Let $M^{\mathrm{spec}}$ be the maximum of the spectral scan process over $n_0\le t\le n_1$. Then $\sup_b|\Pp(M_S\le b)-\Pp^{\mathrm{spec}}(M^{\mathrm{spec}}\le b)|\to0$ in $\PP_{0,n}$-probability. The tail probability $\Pp^{\mathrm{spec}}(M^{\mathrm{spec}}\ge M_S)$ at the observed $M_S$ converges in distribution to the uniform distribution on $(0,1)$ under $\PP_{0,n}$.
\end{theorem}

In Theorem~\ref{thm:spectral-approx}, (S1) and (S2) give the approximation of the whole scan process, and (S3) turns it into the uniform approximation of the distribution function of $M_S$. Supplementary~Section~S.6.3 proves Theorem~\ref{thm:spectral-approx} and shows that (S3) holds whenever fewer than $S$ eigenvectors are retained.

\subsection{An adaptive $p$-value}
\label{ssec:rule}

Theorems~\ref{thm:gaussianprocess} and~\ref{thm:spectral-approx} give two approximations to the null distribution of $M_S$, and which one applies depends on whether $\lambda_{\max}(\mathbf K)$ tends to zero. In practice, we make this choice by comparing $\lambda_{\max}(\mathbf K)$ with a cutoff $\epsilon_n$, and we propose an adaptive $p$-value by a rule that also uses a sample-size threshold $n_*$. If $n<n_*$, we use the permutation $p$-value. If $n\ge n_*$, we use the tail approximation below when $\lambda_{\max}(\mathbf K)\le\epsilon_n^2$, and the spectral approximation of Theorem~\ref{thm:spectral-approx} otherwise. Empirically, we suggest $\epsilon_n^2=\log n/\mathrm{round}(n^{0.7})$ and $n_*=200$ to balance the performance and computation cost. 
For $n\ge n_*$, the adaptive $p$-value takes less computing time than the permutation $p$-value, whether it uses the tail approximation or the spectral approximation. Supplementary~Section~S.7.1 gives the computing times and proves the finite-sample validity of the permutation $p$-value.

The tail approximation of the rule applies the Woodroofe--Siegmund method \citep{woodroofe1982nonlinear,siegmund1988approximate} to $M_G$, as for single-graph scan statistics \citep{chu2019asymptotic}:\begin{equation}
\Pp(M_S>b)
\approx
\frac{b^S e^{-b/2}}{2^{S-2}\Gamma(S/2)^2}
\int_{x_0}^{x_1}
\int_0^{\pi/2}
\mathcal K\,
\nu\!\left(
\sqrt{\frac{2b\,\mathcal K}{n}}
\right)
\sin^{S-1}\vartheta
\cos^{S-1}\vartheta
\,d\vartheta\,du.
\label{eq:tail_approx_finite}
\end{equation}
Here $\mathcal K=\mathcal K(n,u,\vartheta)=h_w(n,u)\sin^2\vartheta+h_{\diff}(n,u)\cos^2\vartheta$, where
\[
h_w(n,u)=\frac{(n-1)(2nu^2-2nu+1)}{2u(1-u)(n^2u^2-n^2u+n-1)},\qquad
h_{\diff}(n,u)=\frac{1}{2u(1-u)},
\]
and $\nu$ is Siegmund's overshoot function, which corrects for the discreteness of $t$. For each fixed $b$, the right-hand side of \eqref{eq:tail_approx_finite} converges as $n\to\infty$, and its limit is asymptotically equivalent to $\PP(M_G>b)$ as $b\to\infty$ \citep{liuji2017locally}. Supplementary~Sections~S.7.2--S.7.3 establish this upper-tail result and derive \eqref{eq:tail_approx_finite}, including the formula used for $\nu$.

For the spectral approximation, we retain the eigenvectors of $\mathbf K$ with eigenvalues at least $\epsilon_n^2$ and draw $D$ independent copies of $M^{\mathrm{spec}}$. If $N$ of the draws are at least $M_S$, the $p$-value is $(1+N)/(D+1)$. With $D$ equal to the number of permutations, the spectral approximation takes less computing time than the permutation $p$-value.
When the eigenvalues of $\mathbf K$ that do not stay away from zero are of smaller order than $\epsilon_n^2$, Corollary~\ref{cor:spectral-rule} shows that the rule retains exactly the eigenvectors whose eigenvalues stay away from zero. When no eigenvalue stays away from zero and (S2) holds, it gives $M_S\dto M_G$ without the convergence required in (C3). Supplementary~Section~S.7.4 proves the corollary.

\begin{corollary}[Selection rule]\label{cor:spectral-rule}
Let $\epsilon_n\to0$, and let probabilities be under $\PP_{0,n}$. Suppose that, with probability tending to one, the covariance matrices in $T_S$ are positive definite and the $m_*$ largest eigenvalues of $\mathbf K$ are at least $\kappa_*$, for a fixed integer $m_*\ge0$ and a fixed $\kappa_*>0$, and that the $(m_*+1)$th largest is $o_{\rm p}(\epsilon_n^2)$. Then, with probability tending to one, the rule retains exactly $m_*$ eigenvectors, so that it uses the tail approximation when $m_*=0$ and the spectral approximation when $m_*>0$. If, in addition, (S2) holds, then $M_S\dto M_G$ when $m_*=0$, and (S1) holds for the retained eigenvectors when $m_*>0$, so that Theorem~\ref{thm:spectral-approx} applies when (S3) also holds.
\end{corollary}

\subsection{Local alternatives}
\label{ssec:local-power}
We study local alternatives, whose departure from the null is of order $n^{-1/2}$, first for any graphs satisfying (C1)--(C3) and then for kernel similarity graphs in high dimension. 
Let the change occur at $\tau^*=\lfloor n\omega\rfloor$ for a fixed $\omega\in[x_0,x_1]$. The first $\tau^*$ observations follow $F_{0,n}$ and the remaining $n-\tau^*$ follow a distribution $F_{1,n}$ on $\mathcal X_n$, with densities $f_{0,n}$ and $f_{1,n}$ relative to a measure $\mu_n$. We write $\PP_{1,n}=F_{0,n}^{\otimes\tau^*}\otimes F_{1,n}^{\otimes(n-\tau^*)}$ for the law of the observations.

Under a local alternative, $f_{1,n}\approx f_{0,n}(1+cn^{-1/2}H_n)$ for a fixed $c\in\RR$ and score functions $H_n$ on $\mathcal X_n$. Let $\rho_{n,s}$ be the sample correlation between the centred degrees $\wt W_{i\cdot}^{(s)}$ and the scores $H_n(Z_i)$, $i=1,\ldots,n$, and write $\boldsymbol\rho_n=(\rho_{n,1},\ldots,\rho_{n,S})^\top$.

\smallskip\noindent(L1)\enspace $E_{F_{0,n}}H_n=0$, $E_{F_{0,n}}H_n^2\to I\in(0,\infty)$, $H_n^2$ is uniformly integrable under $F_{0,n}$, and
\[
n\int\Big(\sqrt{f_{1,n}}-\sqrt{f_{0,n}}-\frac{c}{2\sqrt n}H_n\sqrt{f_{0,n}}\Big)^2d\mu_n\to0 .
\]

\smallskip\noindent(L2)\enspace $\boldsymbol\rho_n\to\boldsymbol\rho$ in $\PP_{0,n}$-probability, for a deterministic vector $\boldsymbol\rho\in\RR^S$.

Condition (L1) specifies a regular local perturbation of the null through differentiability in quadratic mean, with score $H_n$ and information $I$, and the limit $\boldsymbol\rho$ in (L2) determines the noncentrality below.

\begin{proposition}[Local limiting distributions for general graph collections]\label{prop:local-general}
Suppose that (C1)--(C3), (L1), and (L2) hold. Then, under $\PP_{1,n}$, $T_w(\tau^*)$ and $T_{\diff}(\tau^*)$ are asymptotically independent, with
\[
T_w(\tau^*)\dto\chi^2_S,\qquad
T_{\diff}(\tau^*)\dto\chi^2_S(\Lambda),\qquad
\Lambda=c^2\omega(1-\omega)I\,\boldsymbol\rho^\top\boldsymbol\Gamma_{\diff}^{-1}\boldsymbol\rho .
\]
\end{proposition}

The noncentrality $\Lambda$ in Proposition~\ref{prop:local-general} is $R^2$ times the noncentrality $c^2\omega(1-\omega)I$ of the oracle score test, which knows $\tau^*$ and $H_n$. Here $R^2=\boldsymbol\rho^\top\boldsymbol\Gamma_{\diff}^{-1}\boldsymbol\rho$ is the limiting squared
multiple correlation between the scores and the centred degrees of the $S$ graphs. At the rate $n^{-1/2}$, only the difference components carry a first-order signal. Under $\PP_{1,n}$, $\vZ_n$ converges to $\mathbf G$ with a drift added to $\mathbf G_{\diff}$, and the resulting limit of $M_S$ depends on the graphs only through $S$ and $\Lambda$. Supplementary~Section~S.8 proves Proposition~\ref{prop:local-general} and these limits.

In Proposition~\ref{prop:local-general}, $R^2$ is a limit of functionals of the graphs, so its value depends on the construction. For kernel similarity graphs in high dimension, with independent and identically distributed coordinates, $R^2$ reduces to a squared correlation computed from a single coordinate. Let $Z_i\in\RR^d$ have coordinates $Z_{il}$, $l=1,\ldots,d$, that are independent with common distribution $F$ under $H_0$. Under the alternative, each coordinate of $Z_{\tau^*+1},\ldots,Z_n$ has distribution $F_\theta$, where $\{F_\theta\}$ is differentiable in quadratic mean at $\theta=0$ with score $h$ \citep[Chapter~7]{vandervaart2000asymptotic}. The Fisher information $I_h=\int h^2\,dF$ is assumed to lie in $(0,\infty)$. We consider the kernel similarity matrices with weights $W_{ij}^{(s)}=f_s(D_{ij}^{(s)}/d)$, $i\neq j$, which are complete weighted graphs. For independent $X,Y\sim F$, write $\delta_s=E|X^s-Y^s|$ and
\[
g_s(x)=E|x^s-Y^s|-\delta_s,\qquad e_s(x,y)=|x^s-y^s|-\delta_s-g_s(x)-g_s(y).
\]
Here $g_s(x)$ is the average contribution of a coordinate with value $x$ to the dissimilarity $D_{ij}^{(s)}$.

\smallskip\noindent(K1)\enspace $n\to\infty$, $d\to\infty$, and $E|X|^{4S}<\infty$.

\smallskip\noindent(K2)\enspace Each $f_s$ is nonnegative and twice continuously differentiable, $f_s$, $f_s'$, and $f_s''$ are bounded, and $f_s'(\delta_s)\neq0$.

\smallskip\noindent(K3)\enspace The $S\times S$ matrices $\boldsymbol\Sigma_g$ and $\boldsymbol\Sigma_e$ with entries $E\{g_s(X)g_{s'}(X)\}$ and $E\{e_s(X,Y)e_{s'}(X,Y)\}$ are positive definite.

\smallskip\noindent(K4)\enspace $E\{h(X)^4\}<\infty$.

\smallskip
Condition (K1) places no restriction on the relative rates of $n$ and $d$. Its moment condition
makes the distances concentrate around $d\delta_s$ with Gaussian fluctuations. Like (C3), condition (K3) rules out asymptotic collinearity among the graphs.

\begin{theorem}[Kernel similarity graphs in high dimension]\label{thm:local-hd}
Suppose that (K1)--(K3) hold, then conditions (C1)--(C3) hold, and Theorem~\ref{thm:gaussianprocess} applies to these graphs. Suppose in addition that (K4) holds, and let $\theta=c(nd)^{-1/2}$, $F_{0,n}=F^{\otimes d}$, and $F_{1,n}=F_\theta^{\otimes d}$. Then, under $\PP_{1,n}$, $T_w(\tau^*)\dto\chi^2_S$ and $T_{\diff}(\tau^*)\dto\chi^2_S(\Lambda_S)$, where $\Lambda_S=c^2\omega(1-\omega)I_h\,R_S^2$ and
\[
R_S^2=\max_{\vb\neq\bm0}\mathrm{corr}^2\Big\{h(X),\sum_{s=1}^Sb_sg_s(X)\Big\}.
\]
\end{theorem}

The local limits in Theorem~\ref{thm:local-hd} are those of Proposition~\ref{prop:local-general} with score $H_n(z)=d^{-1/2}\sum_{l=1}^dh(z_l)$, information $I_h$, and $R^2=R_S^2$. As a maximum over all combinations of the $g_s$, $R_S^2$ is at least $\mathrm{corr}^2\{h(X),g_s(X)\}$, the value for graph $s$ alone, and it can be much larger. For example, if $F$ is uniform on $[1,2]$ and the alternative density is $1+\theta(x-3/2)$, the graphs with $s=1$ and $s=2$ have $R^2$ equal to $0$ and $0.062$, and the two together have $R_2^2=0.84$. In a simulation with complete Gaussian-kernel graphs, $n=200$, $d=1000$, and $c=30$, MGCPD with both graphs rejects in 72\% of replications, against 7\% and 9\% with either graph alone. Supplementary~Section~S.9 proves Theorem~\ref{thm:local-hd} and gives this example.

Theorem~\ref{thm:local-hd} gives no local power when $h(X)$ is uncorrelated with every $g_s(X)$, since then $R_S^2=0$. This is the case for a location shift of a distribution symmetric about zero, such as a Gaussian mean shift, where every $g_s$ is even and the score is odd. 
The weighted component detects these shifts at the slower rate $\theta=cn^{-1/2}d^{-1/4}$, $c\neq0$. At this rate, $T_w(\tau^*)$ has a noncentral $\chi^2_S$ limit when $d/n\to\infty$, $d/n^2\to0$, the collection contains the graph with $s=1$, and $F$, $h$, and the $f_s$ satisfy moment and smoothness conditions. Supplementary~Section~S.10 gives these conditions, the noncentrality, the proof, and a simulation that empirically validates the limits at both rates.

\subsection{Consistency}
\label{ssec:consistency}

At the true change-point, $T_S$ compares two samples. In fixed dimension, two-sample tests on the minimum spanning tree or on nearest-neighbour graphs with a fixed number of neighbours have trivial power against alternatives of order $n^{-1/2}$ \citep{bhattacharya2019general,bhattacharya2020asymptotic}. We therefore also study alternatives under which the statistic at the true change-point
diverges.

We normalize $T_S$ by a deterministic sequence $\gamma_n$ with $\gamma_n/n\to\infty$, and let probabilities be under $\PP_{1,n}$.

\smallskip\noindent(P1)\enspace With probability tending to one, $\mathbf B_{w,n}$ and $\widetilde{\mathbf W}_3$ are positive definite,
and $\boldsymbol\Gamma_{w,n}\to\overline{\boldsymbol\Gamma}_w$ in
probability, for a deterministic positive-definite correlation
matrix $\overline{\boldsymbol\Gamma}_w$.

\smallskip\noindent(P2)\enspace $\gamma_n^{-1/2}\{Z_w^{(1)}(\tau^*/n),\ldots,Z_w^{(S)}(\tau^*/n)\}^\top\to\mathbf a_w$
in probability, for a deterministic vector $\mathbf a_w\in\RR^S$.

Condition (P1) makes $T_S$ well defined with probability tending to one and is the counterpart of (C3) for the weighted components. Since $T_{\diff}(t)\le n-1$ for every $t$, $\gamma_n^{-1}T_{\diff}(t)\to0$ uniformly in $t$, so (P2) concerns only the weighted components.

\begin{theorem}[Consistency]
\label{thm:consistency}
Suppose that (P1) and (P2) hold and that, for all sufficiently large $n$, $n_0\le\tau^*\le n_1$ and $\{t/n:n_0\le t\le n_1\}\subset[x_0,x_1]$. Let $\Lambda_w=\mathbf a_w^\top\overline{\boldsymbol\Gamma}_w^{-1}\mathbf a_w$. If $\Lambda_w>0$, then $\wh{\tau}/n\to\omega$ in probability, and $\PP_{1,n}(M_S>c_n)\to1$ for every critical value $c_n$ with $c_n=o_{\rm p}(\gamma_n)$.
\end{theorem}

The proof shows that $\gamma_n^{-1}T_S(\lfloor nu\rfloor)$ converges in probability to $\Lambda_w\rho_w^*(u,\omega)^2$ uniformly over the scan range. Because $\rho_w^*(u,\omega)<1$ for $u\neq\omega$, this limit has its unique maximum at $\omega$ when $\Lambda_w>0$, which gives the consistency of $\wh\tau$. For bounded kernel weights and fixed distributions before and after the change, (P1) and (P2) hold with $\gamma_n=n^2$ when the limits of $\mathbf B_{w,n}/n^2$ and $\widetilde{\mathbf W}_3/n^3$ are positive definite. Then $\Lambda_w>0$ if and only if, for at least one graph, the expected weight between the two distributions differs from the average of the expected weights within them. Supplementary~Section~S.11 proves Theorem~\ref{thm:consistency} and this example.

Theorem~\ref{thm:consistency} needs the weighted components to diverge faster than $n$. The following corollary imposes no rate on the divergence and covers changes that only a difference component detects. The corollary also shows that adding graphs to a collection preserves the divergence at the true change-point and hence the consistency of the test. Supplementary~Section~S.11 proves the corollary.

\begin{corollary}[Detection consistency from a single graph]
\label{cor:single-graph-detection}
Let $T^{(s)}(t)$ be the statistic \eqref{eq:TS} computed from graph $s$ alone.
Suppose that the true change-point satisfies $n_0\le\tau^*\le n_1$ and
that $\bSigma_S(\tau^*)$ is positive definite with probability
tending to one. If $T^{(s)}(\tau^*)\to\infty$ in probability for
some $s$, then $\PP_{1,n}(M_S>c_n)\to1$ for every critical value $c_n$ with $c_n=O_{\rm p}(1)$, including $c_\alpha^G$ in Theorem~\ref{thm:gaussianprocess}. 
\end{corollary}

\section{Simulation studies}
\label{sec:simulation}

\subsection{Type I error}
\label{sec:type1}
We assess the type I error of MGCPD, with the adaptive $p$-value of \secref{ssec:rule},
for $n=200$, 500, and 1000 and $d=200$, 500, and 1000. The null distributions are $F^{\otimes d}$,
where $F$ is standard normal, Student $t$ with 20 degrees of freedom ($t_{20}$), the symmetric
Gaussian mixture $\frac12N(0.5,1)+\frac12N(-0.5,1)$, the generalized normal $\mathrm{GN}(0,1,3)$
with shape parameter three, the gamma distribution $\mathrm{Gamma}(5,2)$ with shape five and rate
two, or the standardized Student distribution $\sqrt{3/5}\,t_5$. In Table~\ref{tab:type1-summary} the rates lie between 0.032 and 0.079. For the standardized $t_5$ distribution, $\lambda_{\max}(\mathbf K)$ exceeds $\epsilon_n^2$ in every data set,
so the adaptive $p$-value always uses the spectral approximation. Among the other distributions, it uses the spectral approximation only under $t_{20}$ for at most 9.4\% of the data sets, and the tail approximation otherwise.

Under standardized Student $t_\nu$ null distributions with $d=200$, $\lambda_{\max}(\mathbf K)$ increases as $\nu$ decreases. At $n=200$, the type I error of the tail approximation exceeds 0.1 for $\nu\le5$, reaching 0.173 at $\nu=2.5$. For $\nu=5$, the type I error is 0.125 for the tail approximation and 0.052 for the spectral approximation. Across all values of $\nu$ considered, the adaptive $p$-value maintains type I error between 0.032 and 0.068 for $n=200$ and $500$. 
Supplementary~Section~S.12.1 gives these comparisons for the default collection and for single graphs.

\begin{table}[!htbp]
\tbl{Empirical type I error of MGCPD}
{\setlength{\tabcolsep}{3pt}
\begin{tabular}{@{}l*{9}{c}@{}}
\toprule
 & \multicolumn{3}{c}{$n=200$} & \multicolumn{3}{c}{$n=500$} & \multicolumn{3}{c}{$n=1000$} \\
$F$ & $d=200$ & $500$ & $1000$ & $d=200$ & $500$ & $1000$ & $d=200$ & $500$ & $1000$ \\
\midrule
Normal & 0.062 & 0.049 & 0.048 & 0.053 & 0.041 & 0.045 & 0.042 & 0.046 & 0.032 \\
$t_{20}$ & 0.058 & 0.059 & 0.079 & 0.053 & 0.042 & 0.039 & 0.055 & 0.038 & 0.040 \\
Gaussian mixture & 0.048 & 0.044 & 0.060 & 0.040 & 0.044 & 0.055 & 0.055 & 0.039 & 0.040 \\
Generalized normal & 0.053 & 0.042 & 0.066 & 0.048 & 0.044 & 0.043 & 0.038 & 0.036 & 0.049 \\
$\mathrm{Gamma}(5,2)$ & 0.044 & 0.057 & 0.053 & 0.044 & 0.040 & 0.035 & 0.033 & 0.047 & 0.052 \\
Standardized $t_5$ & 0.052 & 0.053 & 0.034 & 0.049 & 0.051 & 0.045 & 0.054 & 0.041 & 0.053 \\
\bottomrule
\end{tabular}
}

\label{tab:type1-summary}

\end{table}

\subsection{Performance comparison}
\label{sec:performance-comparison}
\label{sec:perf}

We compare MGCPD with the energy-distance method ED \citep{matteson2014nonparametric}, the four graph-based tests of \secref{sec:intro}, the generalized energy-distance method GED \citep{chakraborty2021high}, the kernel method kerSeg \citep{song2023practical}, and an offline adaptation of the Gaussian likelihood-based detector FOCuS \citep{pishchagina2026online}.

The comparison uses $n=200$, $d\in\{200,500,1000\}$, and
a change at $\tau=\lfloor n/2\rfloor$. The competing methods are applied to the untransformed observations.
Setting I is a Gaussian mean shift, and Settings II--VI compare distributions with matching means and variances but different tail weight, skewness, or shape: two standardized $t$ distributions, a $t$ and a normal distribution, a generalized normal and a normal distribution, a lognormal and a gamma distribution, and a Gaussian mixture and a normal distribution. In each setting, dense changes affect all coordinates, partial changes affect the first $\lceil d/3\rceil$ coordinates, dependence changes add AR(1) correlation across coordinates to the dense change, and heterogeneous changes give each coordinate its own value of the changed parameter. Supplementary~Section~S.12.2 gives the parameters of each setting and lists the default implementation of the competing methods.

Table~\ref{tab:performance-d200} reports the results for $d=200$. The joint detection and localization rate in parentheses is the proportion of replications in which a method rejects $H_0$ and its estimate satisfies $|\widehat\tau-\tau|\le0.05n$.
In Settings II--VI, MGCPD is the most powerful method under every change, with power 73--99\% and joint detection and localization rates 47--80\%. The next best method, GED, which compares the coordinatewise distributions, has power of at most 31\%, the four graph-based tests at most 11\%, and ED, kerSeg, and FOCuS at most 7\%. In high dimension, methods based on the Euclidean distance, such as ED and kerSeg, are mainly sensitive to changes in the coordinate means and variances \citep{zhu2021interpoint}, and FOCuS targets a change in mean.

In Setting I, the most powerful methods are GED and ED, with power 91--98\% and 82--96\%, followed by kerSeg and FOCuS with 56--84\%. MGCPD has power 35--60\%, similar to GET and below RING. In Settings II--VI, $T_{\diff}$ has power 86--100\% in every cell, so MGCPD detects these changes mainly through the difference component. In Setting I, $T_{\diff}$ has power 6--9\% and MGCPD relies on the weighted component. For a location shift of a distribution symmetric about zero, the difference component has no signal at the rate $(nd)^{-1/2}$ of \secref{ssec:local-power}. At $d=500$ and $1000$, the methods rank in the same order as at $d=200$. Supplementary~Section~S.12.3 reports the power of the two components separately.

\begin{table}[!htbp]
\tbl{Empirical power and joint detection and localization rates (\%) for Settings I--VI at $d=200$; Part., partial; Dep., dependence; Het., heterogeneous}
{\setlength{\tabcolsep}{3pt}
\begin{tabular}{@{}l*{12}{c}@{}}
\toprule
 & \multicolumn{4}{c}{Setting I} & \multicolumn{4}{c}{Setting II} & \multicolumn{4}{c}{Setting III} \\
\cmidrule(lr){2-5}\cmidrule(lr){6-9}\cmidrule(l){10-13}
Method & Dense & Part. & Dep. & Het. & Dense & Part. & Dep. & Het. & Dense & Part. & Dep. & Het. \\
\midrule
MGCPD & 60(43) & 35(20) & 44(29) & 44(29) & 96(72) & 89(60) & 92(67) & 98(79) & 94(69) & 88(64) & 94(69) & 88(62) \\
ED & 96(81) & 82(64) & 87(66) & 88(72) & 5(1) & 6(1) & 6(1) & 5(2) & 4(1) & 5(1) & 5(0) & 6(1) \\
SWR & 19(5) & 14(4) & 16(6) & 16(5) & 5(0) & 4(0) & 5(0) & 6(0) & 5(0) & 5(0) & 4(0) & 4(0) \\
GET & 54(34) & 35(19) & 44(26) & 43(26) & 7(0) & 8(1) & 10(1) & 9(1) & 6(1) & 8(2) & 4(0) & 6(1) \\
WGB & 6(0) & 7(0) & 6(0) & 7(0) & 6(0) & 5(0) & 5(0) & 5(0) & 5(0) & 6(0) & 4(0) & 6(0) \\
GED & 98(86) & 91(76) & 94(77) & 94(80) & 10(3) & 18(8) & 10(4) & 12(5) & 8(2) & 31(19) & 8(3) & 9(4) \\
kerSeg & 84(72) & 60(47) & 68(55) & 72(60) & 6(0) & 6(0) & 4(1) & 4(0) & 4(0) & 4(0) & 4(0) & 6(0) \\
RING & 73(53) & 53(35) & 63(43) & 61(40) & 8(1) & 10(1) & 9(2) & 7(1) & 6(1) & 8(1) & 5(0) & 6(1) \\
FOCuS & 78(70) & 56(45) & 64(53) & 64(55) & 4(0) & 5(0) & 5(0) & 6(1) & 5(0) & 6(0) & 5(0) & 6(0) \\
\midrule
 & \multicolumn{4}{c}{Setting IV} & \multicolumn{4}{c}{Setting V} & \multicolumn{4}{c}{Setting VI} \\
\cmidrule(lr){2-5}\cmidrule(lr){6-9}\cmidrule(l){10-13}
Method & Dense & Part. & Dep. & Het. & Dense & Part. & Dep. & Het. & Dense & Part. & Dep. & Het. \\
\midrule
MGCPD & 94(70) & 86(60) & 95(70) & 94(72) & 76(52) & 73(47) & 99(80) & 89(62) & 87(60) & 90(66) & 94(70) & 89(65) \\
ED & 6(1) & 5(1) & 6(0) & 5(1) & 5(0) & 6(1) & 5(0) & 5(1) & 4(1) & 4(1) & 5(1) & 5(0) \\
SWR & 5(0) & 4(0) & 5(0) & 5(0) & 5(0) & 6(0) & 6(0) & 5(1) & 5(0) & 5(1) & 6(0) & 6(0) \\
GET & 7(0) & 5(1) & 7(0) & 6(0) & 6(0) & 8(1) & 7(1) & 11(2) & 5(0) & 5(0) & 6(1) & 5(0) \\
WGB & 8(0) & 4(0) & 5(0) & 5(0) & 5(0) & 6(0) & 5(0) & 6(0) & 4(0) & 6(0) & 5(0) & 6(0) \\
GED & 8(3) & 11(6) & 10(3) & 7(4) & 12(5) & 20(11) & 19(9) & 18(9) & 8(2) & 15(7) & 8(3) & 9(4) \\
kerSeg & 5(0) & 6(1) & 6(0) & 5(0) & 4(0) & 4(0) & 4(0) & 5(0) & 5(0) & 6(0) & 5(0) & 6(0) \\
RING & 7(0) & 5(0) & 7(1) & 6(1) & 7(0) & 8(0) & 8(1) & 10(2) & 4(0) & 6(1) & 7(1) & 5(0) \\
FOCuS & 6(0) & 6(1) & 5(0) & 5(0) & 6(0) & 6(0) & 7(0) & 6(0) & 6(1) & 6(1) & 5(1) & 5(0) \\
\bottomrule
\end{tabular}
}
\label{tab:performance-d200}

\end{table}

\subsection{Comparison of graph combinations}
\label{sec:ablation}

To isolate the effect of combining the graphs in a single statistic, we compare MGCPD with three procedures built
from the same graphs. Each is based on the four single-graph tests, which apply MGCPD to one
graph at a time. 
The first is the Bonferroni correction of their $p$-values. 
The second, the permutation minimum-$p$ procedure, rejects when the smallest of these $p$-values is at most a threshold obtained by permutation. The post hoc benchmark is the single-graph test with the smallest $p$-value, used without adjustment for the choice of graph. The comparison uses $n=d=200$ and Settings I--VI of \secref{sec:perf}, with the same four change types and the
corresponding null configurations. Table~\ref{tab:ablation} reports the results.
Supplementary~Section~S.12.4 describes the threshold.

Under every alternative of Settings II--VI, MGCPD is more powerful than the better of the two procedures that combine single-graph tests, by 19 to 68 percentage points. The null rejection rates are 5--6\% for MGCPD and 4--7\% for the two combinations.
Permutation minimum-$p$ is at most four percentage points more powerful than Bonferroni, so a better calibrated combination of single-graph tests recovers little of the gap. MGCPD is also more powerful than the post hoc benchmark under every alternative of Settings II--VI, by 6 to 48 percentage points, although this benchmark rejects 15--18\% of null sequences. In Setting I, where most of the signal is in the graph with $s=1$, MGCPD and the two combinations differ by at most three percentage points, and the post hoc benchmark is more powerful.

Including a graph that carries no signal reduces power only slightly and, by Corollary~\ref{cor:single-graph-detection}, does not affect consistency. Adding an independent noise graph to the default collection lowers power by at most 3.2 percentage points. 
Supplementary~Section~S.12.5 reports this comparison and those of collections with different numbers of graphs.

\begin{table}[!htpb]
\tbl{Empirical rejection rates (\%) for procedures using the same graphs at $d=200$; Part., partial; Dep., dependence; Het., heterogeneous}
{\setlength{\tabcolsep}{2pt}
\begin{tabular}{@{}l*{15}{c}@{}}
\toprule
 & \multicolumn{5}{c}{Setting I} & \multicolumn{5}{c}{Setting II} & \multicolumn{5}{c}{Setting III} \\
\cmidrule(lr){2-6}\cmidrule(lr){7-11}\cmidrule(l){12-16}
Procedure & Null & Dense & Part. & Dep. & Het. & Null & Dense & Part. & Dep. & Het. & Null & Dense & Part. & Dep. & Het. \\
\midrule
MGCPD & 5 & 60 & 35 & 44 & 44 & 6 & 96 & 89 & 92 & 98 & 6 & 94 & 88 & 94 & 88 \\
Bonferroni & 5 & 58 & 37 & 46 & 47 & 7 & 70 & 56 & 62 & 79 & 6 & 55 & 45 & 55 & 52 \\
Permutation minimum-$p$ & 5 & 58 & 36 & 46 & 46 & 6 & 66 & 50 & 58 & 74 & 6 & 54 & 46 & 52 & 50 \\
Post hoc & 15 & 77 & 55 & 66 & 65 & 18 & 84 & 77 & 80 & 92 & 17 & 74 & 72 & 75 & 70 \\
\midrule
 & \multicolumn{5}{c}{Setting IV} & \multicolumn{5}{c}{Setting V} & \multicolumn{5}{c}{Setting VI} \\
\cmidrule(lr){2-6}\cmidrule(lr){7-11}\cmidrule(l){12-16}
Procedure & Null & Dense & Part. & Dep. & Het. & Null & Dense & Part. & Dep. & Het. & Null & Dense & Part. & Dep. & Het. \\
\midrule
MGCPD & 5 & 94 & 86 & 95 & 94 & 6 & 76 & 73 & 99 & 89 & 6 & 87 & 90 & 94 & 89 \\
Bonferroni & 6 & 45 & 41 & 43 & 45 & 5 & 11 & 16 & 27 & 21 & 4 & 36 & 46 & 45 & 46 \\
Permutation minimum-$p$ & 5 & 44 & 42 & 43 & 45 & 4 & 15 & 15 & 31 & 25 & 4 & 36 & 47 & 44 & 46 \\
Post hoc & 17 & 69 & 67 & 68 & 69 & 16 & 28 & 31 & 51 & 44 & 16 & 60 & 70 & 68 & 66 \\
\bottomrule
\end{tabular}
}
\label{tab:ablation}
\end{table}

\section{Real-data applications}
\label{sec:realdata}

We illustrate MGCPD on daily US equity returns around major market events.
Such events can shift the mean, the volatility, and the dependence of returns
across stocks at once, and which of these changes occurs is unknown
beforehand. Because the events are dated, the estimated change-points can be
compared with reference dates. We consider three events: the first trading day
after the August 2011 downgrade of US sovereign debt, the 2016 presidential
election, and the first major COVID-19 sell-off in February 2020.

The adjusted closing prices were collected from Yahoo Finance with the
open-source download script of \citet{onyshchak2020download}. The same 200 stocks, drawn at random from stocks with
complete returns, are used for every event. As in event studies
\citep{mackinlay1997event}, the window for each event contains the 15 returns
ending on the reference date and the 15 following returns, giving $n=30$. All
methods are applied to the same sequence $Z_i\in\mathbb{R}^{200}$. The daily log returns of each stock are standardized within each window. 

Table~\ref{tab:stock} reports the distance, in calendar days, between each
estimated change date and the reference date. With 200, 500, and 1000 stocks, MGCPD is the only method that rejects $H_0$ in all three windows, and its estimates lie within a week of the reference dates. At the debt downgrade and the COVID-19 sell-off, MGCPD places its estimate at least as close to the reference date as every competing method that rejects. Supplementary~Section~S.13.1
describes the data and reports the panels of 500 and 1000
stocks.

\begin{table}[!htbp]

\tbl{Distance, in calendar days, between the estimated change-point and the
reference date for the US equity-market events, and number of rejections; $\dagger$ marks a method
that does not reject $H_0$, and -- marks ED, which returns no
estimate without a rejection}
{\setlength{\tabcolsep}{3pt}
\begin{tabular}{@{}l*{9}{c}@{}}
\toprule
Event & MGCPD & ED & SWR & GET & WGB & GED & kerSeg & RING & FOCuS \\
\midrule
US debt downgrade, 2011-08-08 & 5 & -- & 17$\dagger$ & 5 & 5$\dagger$ & 5$\dagger$ & 5$\dagger$ & 11$\dagger$ & 0$\dagger$ \\
2016 presidential election, 2016-11-09 & 6 & 5 & 5$\dagger$ & 16$\dagger$ & 9$\dagger$ & 5 & 5 & 16$\dagger$ & 5 \\
COVID-19 sell-off, 2020-02-24 & 3 & -- & 11 & 3 & 16 & 3 & 11 & 3 & 18$\dagger$ \\
\addlinespace
Rejections (of 3) & 3 & 1 & 1 & 2 & 1 & 2 & 2 & 1 & 1 \\
\bottomrule
\end{tabular}
}

\label{tab:stock}

\end{table}

Supplementary~Section~S.13.2 also applies MGCPD to weekly US Senate voting networks around the 17 changes of Congress from 1993 to 2025, retaining the weeks with at least five roll calls. MGCPD and RING reject at ten of the 17 changes, against at most nine for the other methods. MGCPD places the estimate within five retained weeks of the start of the new Congress at eight changes, against at most six for the other methods.

\section{Discussion}
\label{sec:discussion}

The theory assumes a fixed number of graphs whose limiting cross-graph correlation matrices are positive definite. This assumption favours a few graphs that are sensitive to different types of change over many similar ones. When the number of graphs grows with the sample size, the covariance matrices may become nearly singular, and whether regularization or data-adaptive graph selection preserves a tractable null distribution remains open.

The adaptive $p$-value also applies to single-graph scan statistics of the same form. The sample size $n_*$ is chosen by computing cost, and the form of the cutoff $\epsilon_n$ is heuristic. A cutoff with a finite-sample guarantee is left open.
Other representations, such as graphs built from network distances for network-valued observations, can be used in the same way. Localization rates, changed-interval and multiple change-point alternatives, temporally dependent sequences, and sequential monitoring are left for future work.

\section*{Code availability}
An R package implementing the method is available at \url{https://github.com/chaoqiw0324/mgcpd}.

\section*{Declaration of the use of generative AI and AI-assisted technologies}
During the preparation of this work the authors used GPT-5.6 in order to check mathematical arguments, polish the language, and improve the clarity. After using this tool the authors reviewed and edited the content as necessary and take full responsibility for the content of the publication.

\end{document}